\documentclass[runningheads]{llncs}

\usepackage{lmodern,microtype,amsmath,amssymb,booktabs,graphicx,url,float}
\usepackage[hidelinks]{hyperref}

\title{StrandXAI: Motif Localization, Spacing Generalization, and Strand Robustness in Genomics}

\titlerunning{StrandXAI}

\author{
Sepehr Salem Ghahfarokhi\inst{1} \and
Mohammed Nayeem Uddin\inst{1} \and
M. Moein Esfahani\inst{2} \and
Amir Sabbaghziarani\inst{2} \and
Armin Mikler\inst{1} \and
Raj Sunderraman\inst{1} \and
Murray Patterson\inst{1} \and
Mohammed Alser\inst{1}
}

\authorrunning{S. Salem Ghahfarokhi et al.}

\institute{
Department of Computer Science, Georgia State University,
Atlanta, GA, USA\\
\email{ssalemghahfarokhi1@gsu.edu, muddin21@gsu.edu}\\
\email{amikler@gsu.edu, rsunderraman@gsu.edu}\\
\email{mpatterson30@gsu.edu, malser@gsu.edu}
\and
Translational Research in Neuroimaging and Data Science (TReNDS)\\
\email{Mesfahani1@gsu.edu, asabbaghziarani1@gsu.edu}
}

\begin{document}
\maketitle
\begin{abstract}

Attribution-based explanation methods are widely used to identify
relevant sequence features in genomic deep learning models.
However, accurate motif localization does not necessarily reflect
a model's ability to learn relationships between genomic features.
In this work, we present StrandXAI, a systematic empirical
investigation of motif localization, spacing generalization, and
reverse-complement robustness in genomic models. Across 12 matched
experimental configurations, increasing the convolutional receptive
field from 25 to 71 bp through dilation improves incorrect-spacing
rejection from 19.0\% to 89.0\% under identical training budgets.
Despite this substantial difference, in silico mutagenesis identifies
both motifs in 85.1\% of positive-example evaluations of the
smaller-field model, while uniform-baseline Integrated Gradients
favors this model in 11 of 12 localization comparisons. Experiments
with pretrained DNA encoders further reveal that accurate motif
localization can coexist with spacing-related prediction errors.
In a complementary clinical evaluation involving 7,949
country-held-out rifampicin-resistance isolates, reverse-complement
augmentation improves prediction agreement from 38.09\% to 97.60\%
with minimal change in forward AUROC. These findings highlight the
limitations of motif localization as a criterion for model selection
and motivate the independent evaluation of relational generalization,
predictive discrimination, and strand consistency in genomic
explainable artificial intelligence.

\end{abstract}
\section{Introduction}

Deep learning has achieved substantial progress in genomic sequence
analysis, enabling the prediction of regulatory activity, transcription
factor binding, and phenotypic outcomes directly from DNA
sequences~\cite{deepsea,enformer,bpnet}. Despite these advances,
understanding the sequence features underlying model predictions
remains a fundamental challenge. Explainable artificial intelligence
(XAI) methods have emerged as important tools for interpreting genomic
models by assigning importance scores to individual nucleotides and
identifying sequence regions associated with their predictions.

However, genomic function depends not only on the presence of individual
motifs but also on their spatial organization and
interactions~\cite{bpnet,donohue}. This distinction raises a fundamental
question: can attribution-based localization distinguish a model that
recognizes individual motifs from one that learns their spatial
relationships? An attribution map may accurately highlight both motifs
even when the underlying model fails to distinguish valid from invalid
inter-motif configurations. Consequently, high localization scores do
not necessarily reflect the ability of a model to generalize
relationships between genomic features. This discrepancy has important
implications for the reliability of attribution-based evaluation and
model selection.

A complementary challenge arises from the reverse-complement (RC)
symmetry of DNA. For genomic prediction tasks in which the target is
invariant to sequence orientation, a sequence and its reverse
complement should yield consistent predictions. However, strong
predictive discrimination in one orientation does not guarantee
consistent predictions or explanations across orientations.
Although RC-aware modeling has been extensively
investigated~\cite{mallet,zhou,caduceus}, the relationship between
predictive discrimination, attribution localization, and explanation
consistency requires independent evaluation.

\begin{figure}[!htbp]
    \centering
    \includegraphics[width=0.70\linewidth]
    {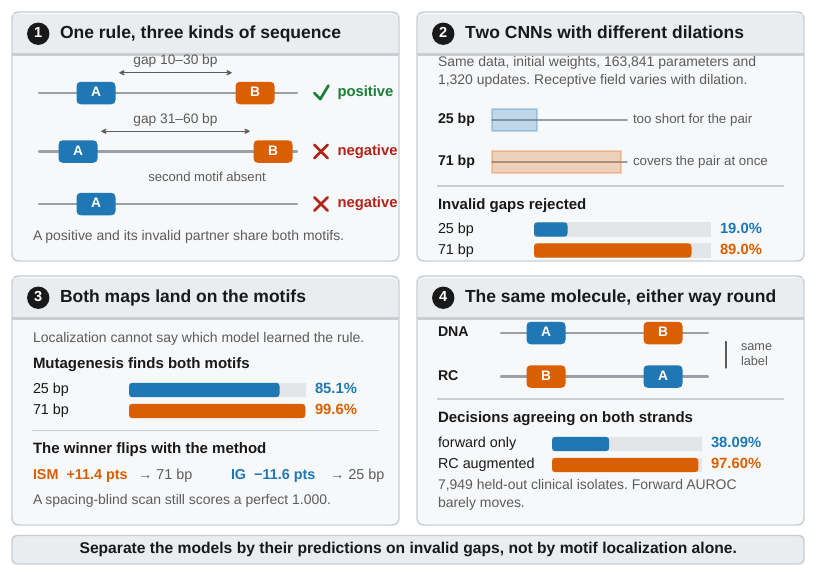}
    \caption{Overview of StrandXAI. (1) Matched positive and invalid-gap
sequences preserve motif identities and nucleotide composition
while varying inter-motif spacing; the illustrated invalid gaps
span 31--60 bp. (2) Two CNNs with identical training data,
initial weights, parameter counts, and optimization budgets
differ in dilation and receptive field. (3) In silico mutagenesis
frequently localizes both motifs in both models, while
localization-based model preferences depend on the attribution
method. (4) Reverse-complement augmentation improves prediction
agreement across sequence orientations. Synthetic CNN results
are averaged over 12 matched configurations, and clinical
agreement is evaluated on 7,949 country-held-out isolates.}
    \label{fig:design}
\end{figure}

In this work, we present StrandXAI, a systematic empirical investigation
of motif localization, spacing generalization, and strand robustness
in genomic models. As illustrated in Fig.~\ref{fig:design}, accurate
motif localization can coexist with substantially weaker spacing
generalization, while strong forward-strand predictive discrimination
does not necessarily imply reverse-complement consistency. These
observations motivate an evaluation framework that distinguishes
the identification of relevant sequence features from the
generalization of their relationships and the consistency of model
behavior across sequence orientations.
We construct controlled sequence pairs that preserve motif identities,
sequence background, and nucleotide composition while varying
inter-motif spacing. Using convolutional neural networks trained
under matched conditions, we investigate whether localization-based
model rankings agree with rankings based on held-out spacing
generalization. We extend this analysis to classifiers constructed
from frozen pretrained DNA encoders with linear readouts and
examine whether successful motif localization can coexist with
spacing-related prediction errors within matched sequence pairs.
Furthermore, we investigate strand robustness across synthetic
tasks, authentic sequencing backgrounds with implanted motifs,
and clinical rifampicin-resistance prediction.

The main contributions of this work are summarized as follows:

\begin{itemize}

    \item We establish an empirical separation between motif
    localization and spacing generalization through controlled
    comparisons of genomic models under matched training conditions.

    \item We demonstrate that attribution-based model selection
    depends on the explanation method, localization metric,
    and checkpoint selection, and can favor models with
    substantially weaker spacing generalization.

    \item We identify the coexistence of successful motif
    localization and spacing-related prediction errors in
    classifiers constructed from frozen pretrained DNA encoders.

    \item We demonstrate that attribution localization,
    predictive discrimination, and reverse-complement consistency
    capture distinct properties of genomic models, motivating
    their independent evaluation across controlled and clinically
    relevant prediction tasks.

\end{itemize}
\section{Related Work}

\paragraph{Genomic motif representation and interactions.}
Deep learning models have been widely employed to characterize
regulatory mechanisms from DNA sequences~\cite{deepsea,enformer}.
Koo and Eddy~\cite{kooeddy} demonstrated that architectural choices
influence motif representation in convolutional neural networks,
while Seqgra~\cite{seqgra} introduced synthetic regulatory grammars
for genomic model selection. Other studies have investigated
motif interactions and sequence context through interaction maps,
base-resolution prediction, and global importance
analysis~\cite{dfim,bpnet,global}. These studies establish the
importance of relational information in genomic prediction.
Our work investigates whether attribution localization can
distinguish models with different levels of spacing generalization
under matched training conditions.

\paragraph{Attribution evaluation in genomics.}
The reliability of attribution-based explanations has been
investigated through sanity checks, surrogate models, and
systematic evaluation protocols~\cite{sanity,squid,zhouposition}.
Lemanczyk et al.~\cite{lemanczyk} demonstrated that motif interactions
and negative-set construction influence attribution behavior.
Lakshmanan et al.~\cite{lak} examined the distinction between
motif localization and grammar satisfiability, while Majdandzic
et al.~\cite{consistent} investigated model selection based on
predictive performance and attribution consistency.
Complementary to these studies, we examine whether localization-based
model preferences agree with independently measured spacing
generalization and whether successful motif localization can coexist
with prediction errors within matched sequence pairs.

\paragraph{Reverse-complement robustness.}
Reverse-complement symmetry has motivated the development of
conjoined architectures, equivariant neural networks, and
consistency-based learning approaches
~\cite{deepac,mallet,zhou,caduceus,rccr}.
Crabb\'e and van der Schaar~\cite{equiv} further established the
importance of evaluating explanation invariance and equivariance
under input transformations. Rather than proposing a new
RC-aware architecture, our study investigates the relationship
between directional predictive discrimination, probability
agreement, and attribution consistency. We additionally examine
the clinical implications of strand sensitivity using
country-held-out rifampicin-resistance prediction.
\section{Methodology}
\subsection{Controlled Motif Spacing and CNN Architectures}

\paragraph{Synthetic sequence construction.}
To investigate the relationship between motif localization and
relational learning, we construct a controlled binary classification
task in which the target depends on both motif presence and
inter-motif spacing. Each positive sequence contains two 8-bp motifs
separated by a gap of 10--30 bp, whereas negative sequences contain
either a single motif or two motifs with invalid spacing. For
negative sequences containing both motifs, the sequence background,
motif identities, and nucleotide composition are preserved relative
to their corresponding positive sequences. This construction enables
the evaluation of spacing generalization independently of motif
identity and nucleotide composition.

For each sequence length ($L \in \{150,300\}$), we generate 1,000
positive--negative pairs and partition them into training, validation,
and test sets using a 70:15:15 ratio, preserving pair membership
across partitions. Class labels and motif coordinates are verified
under reverse-complement transformations.

Predictive performance is evaluated using overall AUROC and spacing
AUROC, where the latter considers only positive sequences and
incorrectly spaced negatives. At a classification threshold of
0.5, we additionally report valid-spacing acceptance and
invalid-spacing rejection to distinguish successful spacing
discrimination from degenerate classification behavior.

\paragraph{CNN architecture and receptive field.}
To examine the influence of receptive field on spacing
generalization, we employ two CNN architectures, denoted as
Models B and C. Both architectures consist of four convolutional
layers followed by global max pooling and a binary classification
output, with an identical parameter count of 163,841. Model B
uses unit dilation, resulting in a receptive field of 25 bp,
whereas Model C employs dilation rates of $\{1,2,4,8\}$,
resulting in a receptive field of 71 bp.

Given that a valid motif configuration spans 26--46 bp, the
receptive field of Model C can encompass both motifs within a
single final-layer receptive field, whereas that of Model B cannot.
Nevertheless, global max pooling allows both architectures to
aggregate responses across sequence positions. Furthermore, dilation
modifies the spatial sampling pattern in addition to receptive
field size; therefore, the architectural comparison does not
isolate receptive field size alone.

\paragraph{Matched training protocol.}
To control for differences in optimization budgets arising from
validation-based checkpoint selection, both architectures are
trained for a fixed duration of 60 epochs, corresponding to
1,320 optimization updates. Experiments are conducted across two
sequence lengths, two training regimes (forward-only and
reverse-complement augmentation), and three random seeds,
yielding 12 matched experimental configurations.

Within each configuration, both architectures share identical
weight initialization, minibatch ordering, augmentation realizations,
batch size (64), learning rate ($10^{-3}$), and weight decay
($10^{-2}$). The experimental grid is repeated using the same
random seeds to assess computational reproducibility, yielding
48 verified checkpoints across both architectures and repetitions.
These repetitions assess run-to-run variability rather than
providing additional independent random seeds.
\subsection{Attribution-Based Localization and Statistical Analysis}

\paragraph{Attribution methods.}
To investigate whether attribution-based explanations reflect
spacing generalization, we evaluate six distinct attribution
configurations: gradient-based saliency ($L_2$ norm), input
$\times$ gradient, Integrated Gradients (IG)~\cite{ig} with zero
and uniform baselines using 64 integration steps, DeepLIFT
\cite{deeplift} with a zero baseline, and in silico mutagenesis
(ISM). For ISM, nucleotide importance is quantified as the
magnitude of the mean change in the prediction logit across
the three possible nucleotide substitutions. Under one-hot
encoding, signed saliency projected onto the observed nucleotide
is equivalent to input $\times$ gradient and is therefore excluded
as a separate method.

\paragraph{Motif localization.}
For an input sequence $x$ of length $L$, let
$\mathbf{a}(x)\in\mathbb{R}^{L}$ denote its per-nucleotide
attribution scores. Given the disjoint ground-truth motif masks
$M_A$ and $M_B$, localization accuracy is quantified using
precision at the top 16 attributed positions:

\begin{equation}
    \mathrm{P@16}(x) =
    \frac{|T_{16}(x)\cap(M_A\cup M_B)|}{16},
    \label{eq:localization}
\end{equation}

where $T_{16}(x)$ represents the indices of the 16 largest
absolute attribution scores, with ties resolved in ascending
positional order. Both motifs are considered successfully localized
when at least four nucleotides from each motif are included in
$T_{16}(x)$.

To establish reference performance, we consider a random ranking
baseline with expected precision $16/L$ and a model-independent
motif scanner that identifies exact motif occurrences in either
sequence orientation without considering their spatial relationship.

Attribution maps are evaluated on a common subset of 60 positive
test sequences per sequence length, selected deterministically by
record identifier. Misclassified sequences are retained to avoid
conditioning localization performance on successful prediction.
Sensitivity analyses are additionally conducted on jointly correctly
classified sequences and, for the five non-ISM configurations, on
all 150 positive test sequences per length.

\paragraph{Statistical analysis.}
Architectural differences are quantified using paired comparisons
between Models B and C, with equal weighting across the 12 matched
experimental configurations. Uncertainty is estimated using crossed
percentile bootstrap intervals based on 10,000 resamples of random
seeds and test sequences. Seed draws are shared across experimental
conditions, while sequence draws are shared across architectures
and attribution methods within each sequence length, preserving
the dependence structure of the matched experimental design.

Given the limited number of independent training seeds ($n=3$),
the resulting confidence intervals are interpreted descriptively
without adjustment for multiple comparisons. The minimum attainable
two-sided seed-level exact sign-flip probability is $p=0.25$.
Consequently, we additionally report the direction of paired
differences across experimental configurations rather than treating
these configurations as independent training replicates.
\subsection{Evaluation of Pretrained DNA Encoders}

\paragraph{Frozen representation learning.}
To examine whether the relationship between motif localization
and spacing generalization extends beyond convolutional
architectures, we evaluate three pretrained genomic encoders:
DNABERT-2-117M~\cite{dnaberttwo}, Nucleotide Transformer v2
(500M)~\cite{nt}, and HyenaDNA-small-32k~\cite{hyenadna}.
All encoder parameters are frozen, and the experiments use
the same 150-bp dataset partition established for the CNN
evaluation.

Sequence-level representations are obtained by mean pooling
the content-token embeddings and standardizing the resulting
features using training-set statistics. A logistic regression
classifier is trained on these representations, with its inverse
regularization parameter selected from
$\{0.01,0.1,1,10\}$ according to validation AUROC. Each primary
readout is fitted deterministically using forward-oriented
sequences and evaluated at a fixed classification threshold
of 0.5.

\paragraph{Matched-pair attribution analysis.}
Motif localization is evaluated using ISM, with each perturbed
sequence independently retokenized to account for potential
changes in token boundaries. We retain the same 60 positive
test sequences used in the CNN attribution analysis, including
20 sequences with verified incorrectly spaced counterparts.

For each matched pair, we examine whether both motifs are
successfully localized in the positive sequence while the
corresponding incorrectly spaced sequence is classified as
positive. This analysis quantifies the coexistence of successful
motif localization and spacing-related prediction errors without
conditioning on correct classification of the positive sequence.

\paragraph{Positional representation analysis.}
To investigate whether mean pooling limits the accessibility
of positional information, we additionally evaluate classification-token
representations, where available, and position-preserving readouts.
Token representations are mapped to their corresponding nucleotide
positions and projected into a 64-dimensional feature space using
a fixed Gaussian projection. The resulting representations are
aggregated within $K\in\{2,5,10,25\}$ ordered positional bins,
producing sequence representations of dimension $64K$.

As a dimensionality-matched control, positional bins are independently
shuffled within each sequence, preserving feature dimensionality
while disrupting consistent positional correspondence. An additional
encoder-independent baseline applies a linear classifier directly
to full-position one-hot sequence representations. Uncertainty in
comparative performance is estimated using paired bootstrap
resampling that preserves matched sequence pairs.
\subsection{Reverse-Complement Robustness and Genomic Evaluation}

\paragraph{Strand consistency metrics.}
For a DNA sequence $x$, let $R(x)$ denote its reverse complement
and $f(x)\in[0,1]$ its predicted positive-class probability.
For the strand-invariant tasks considered in this study, the
ground-truth label satisfies $y(x)=y(R(x))$. However, invariance
of the target does not necessarily imply invariance of the
learned predictor.

We characterize strand robustness at the levels of predictive
discrimination, classification agreement, and probability
consistency. Predictive discrimination is evaluated using AUROC
for each sequence orientation, while classification agreement
$A_o$ measures the proportion of identical binary predictions
across forward and reverse-complement sequences. Probability
consistency is quantified as the mean absolute difference
between paired predictions:

\begin{equation}
    D_{\mathrm{RC}} =
    \frac{1}{n}\sum_{i=1}^{n}
    \left|f(x_i)-f(R(x_i))\right|.
    \label{eq:rc_consistency}
\end{equation}

To account for agreement arising from marginal prediction
distributions, we additionally compute Cohen's kappa. Given
the forward and reverse-complement predicted positive rates
$q_f$ and $q_r$, respectively, the expected agreement under
independent decisions is

\begin{equation}
    A_e=q_fq_r+(1-q_f)(1-q_r).
\end{equation}

The chance-adjusted agreement is then defined as

\begin{equation}
    \kappa=\frac{A_o-A_e}{1-A_e},
    \qquad A_e<1.
\end{equation}

This distinction is particularly important for degenerate
predictors. If every reverse-complement sequence is classified
as positive, then $A_o=A_e=q_f$ and $\kappa=0$ for $q_f<1$.
Furthermore, identical constant predictions yield perfect
observed agreement but undefined $\kappa$. Consequently,
a fixed agreement baseline of 0.5 is inappropriate without
considering the marginal prediction distributions.

Explanation consistency is evaluated independently by aligning
reverse-complement attribution maps to their corresponding
forward-sequence coordinates. Given the attribution map
$\mathbf{a}(x)$, strand-wise explanation similarity is defined as

\begin{equation}
    r_{\mathrm{RC}}(x)=
    \operatorname{corr}\left(
    \mathbf{a}(x),
    \operatorname{rev}(\mathbf{a}(R(x)))
    \right),
\end{equation}

where $\operatorname{corr}$ denotes Pearson correlation and
$\operatorname{rev}$ reverses the nucleotide coordinates of
the attribution map.

\paragraph{Reverse-complement consistency strategies.}
To investigate the influence of different symmetry-enforcing
strategies, a separate synthetic experiment evaluates Model C
under four configurations: forward-only training, reverse-complement
augmentation, test-time logit averaging, and conjoined
training~\cite{zhou,deepac}. The latter two approaches enforce
prediction symmetry through averaging of forward and
reverse-complement logits. The original classification threshold
is retained across configurations to evaluate the effect of
each strategy on both symmetry and predictive performance.

\paragraph{Evaluation on authentic sequencing backgrounds.}
To examine the robustness of the controlled spacing task beyond
synthetically generated sequence backgrounds, motifs are embedded
within 101-bp sequencing reads obtained from four bacterial species.
Although the sequence backgrounds are authentic, the implanted
motifs and corresponding classification labels remain synthetic.

To minimize genomic overlap between dataset partitions, mapped
reads are assigned using 10-kb genomic blocks with 200-bp buffers.
This procedure retains 7,856 of the original 12,000 sequences
across 1,391 genomic blocks, with no retained block shared between
partitions. Due to incomplete mapping and differences in retention
across bacterial species, this separation guarantee applies only
to the retained mapped sequences.

\paragraph{Clinical rifampicin-resistance prediction.}
We further investigate strand robustness in a clinically relevant
genomic prediction task using measured rifampicin-resistance
phenotypes from the CRyPTIC dataset~\cite{nejm,cryptic,release}.
Of the 28,824 eligible isolates, 926 related development isolates
and 235 isolates lacking variant information are excluded,
resulting in a final cohort of 27,663 isolates.

The development cohort comprises 19,714 isolates from 11
countries, with a resistance prevalence of 27.70\%. An independent
country-held-out test partition comprises 7,949 isolates from
China, India, Italy, and Vietnam, with a resistance prevalence
of 39.40\%.

A four-block CNN is trained on reconstructed 3,519-bp
\textit{rpoB} sequences represented using five input channels,
including an unknown-base channel for masked insertion and
deletion spans. Reverse-complement augmentation is implemented
by randomly selecting the sequence orientation during training.
Logistic regression, boosting, and a catalogue-independent
rifampicin resistance-determining region (RRDR) SNP-based rule
covering codons 426--452 serve as reference-coordinate baselines.

Model selection is performed using mean area under the
precision--recall curve (AUPRC) across leave-one-country-out
validation folds. Feature fitting is restricted to the corresponding
training partitions, and training isolates within 12 SNPs of
validation isolates are excluded, accounting for 448 observations.

A separate diagnostic evaluation uses 3,000 held-out development
isolates per seed across three seeds per training condition.
The final country-held-out evaluation uses one trained model
per condition. Reverse-orientation AUROC is unavailable for
this final evaluation, limiting the corresponding analysis to
the recorded prediction and strand-consistency metrics.
\section{Results}
The experimental evaluation examines whether accurate motif
localization reflects successful spacing generalization and
whether predictive performance guarantees strand consistency.
We compare convolutional architectures under matched training
conditions to establish a controlled reference for evaluating
attribution-based model preferences. The analysis is extended
to pretrained DNA encoders to assess the relationship between
motif localization and spacing-related prediction errors.
Strand robustness is subsequently evaluated across synthetic
sequences, authentic sequencing backgrounds, and clinical
rifampicin-resistance prediction, distinguishing predictive
discrimination from prediction and explanation consistency.
\subsection{Spacing Generalization under Matched Training}

To determine whether the observed difference in spacing
generalization arises from architectural differences rather than
unequal training duration, we compare Models B and C under
identical optimization budgets. Using validation-selected
checkpoints, Models B and C achieve incorrect-spacing rejection
rates of 13.93\% and 90.38\%, respectively. After controlling
for training duration, the corresponding rejection rates are
19.0\% and 89.0\%, resulting in a difference of 70.0 percentage
points (95\% bootstrap interval: 64.2--75.7).

\begin{figure}[!htbp]
    \centering
    \includegraphics[width=.78\linewidth]{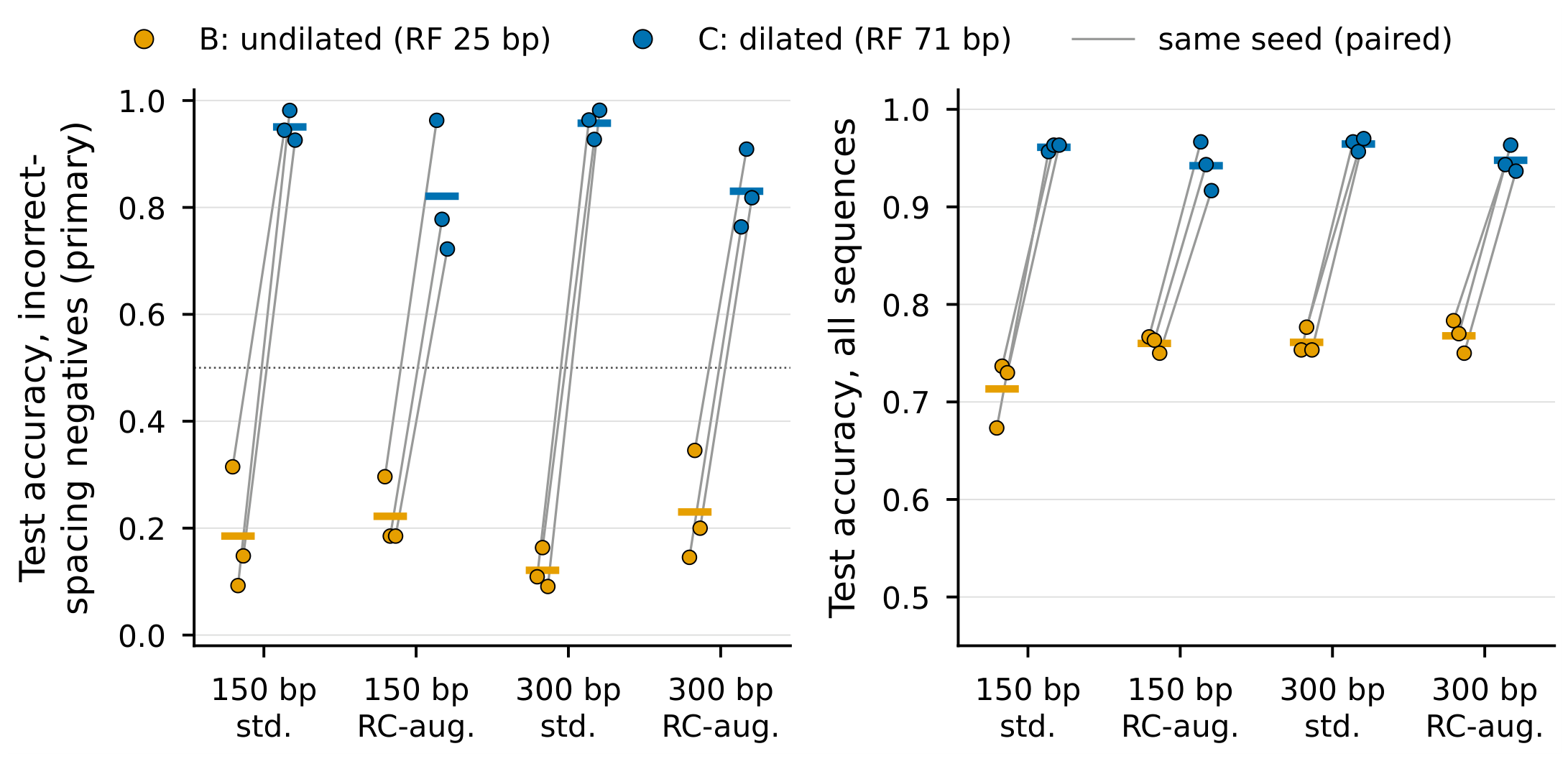}
   \caption{Comparison of held-out predictive performance between
the undilated CNN (Model B, RF = 25 bp) and the dilated CNN
(Model C, RF = 71 bp) after 60 training epochs. The left panel
shows incorrect-spacing rejection, while the right panel shows
overall classification accuracy. Individual points represent
random seeds, horizontal colored bars indicate mean performance,
and gray lines connect matched models across sequence lengths
and training regimes. The dotted line denotes a rejection rate
of 0.5.}
    \label{fig:fixed}
\end{figure}

As shown in Fig.~\ref{fig:fixed}, Model C consistently
outperforms Model B in incorrect-spacing rejection across all
12 matched experimental configurations. Repeating the experimental
grid with the same random seeds yields a comparable difference
of 72.1 percentage points (95\% bootstrap interval: 65.7--78.3),
with the same direction of improvement across all configurations.
These findings indicate that unequal training duration alone
cannot account for the observed spacing-generalization gap.

Notably, Model B achieves an incorrect-spacing rejection rate
of 96.3\% on the training set, compared with only 19.0\% on
the test set. This discrepancy indicates that the smaller
receptive-field architecture can fit the training examples
but struggles to generalize the underlying spacing rule to
unseen sequences.

Although both architectures reject more than 94\% of
single-motif negatives, Model C exhibits substantially stronger
overall predictive performance, achieving an AUROC of 0.991
and an accuracy of 95.4\%, compared with 0.803 and 75.1\%
for Model B. Acceptance rates for valid motif configurations
are 82.2\% and 98.2\% for Models B and C, respectively.
The ability of both architectures to reject single-motif
negatives suggests that their performance difference is not
solely attributable to recognizing individual motifs, but
is particularly associated with discriminating their spatial
relationships.

This interpretation is further supported by composition-preserving
sequence interventions performed on the original validation-selected
checkpoints. Relocating a motif from a valid to an invalid
spacing configuration shifts the mean predicted probability
across the decision threshold only for Model C.

Collectively, these results establish an empirical distinction
between the two architectures in spacing generalization,
providing a controlled behavioral reference for the subsequent
evaluation of attribution-based motif localization.
\subsection{Motif Localization and Spacing-Aware Model Selection}

The substantial difference in spacing generalization between
Models B and C provides a controlled setting for investigating
whether attribution-based localization reflects a model's
ability to learn relationships between genomic features.
Despite its limited spacing generalization, Model B achieves
a mean P@16 of 0.877 using ISM, successfully localizing both
motifs in 85.1\% of positive-example evaluations. Model C
achieves a corresponding P@16 of 0.991 and a joint motif
detection rate of 99.6\%.

Importantly, the model-independent motif scanner achieves
perfect localization ($\mathrm{P@16}=1.000$) at both sequence
lengths without evaluating the distance between motifs.
This provides a direct counterexample to the assumption that
accurate motif localization establishes successful learning
of inter-motif relationships.

\begin{table}[!htbp]
\centering
\caption{Comparison of forward-strand motif localization (P@16)
across attribution methods for Models B (25-bp receptive field)
and C (71-bp receptive field) after matched training for 60 epochs.
Scores are averaged across 12 matched experimental configurations.
Paired differences ($C-B$) and their unadjusted 95\% crossed
bootstrap intervals are reported in percentage points.}
\label{tab:xai}
\begin{tabular}{@{}lrrrr@{}}
\toprule
Method & B & C & $C-B$ & 95\% interval\\
\midrule
Saliency ($L_2$)       & .500 & .639 & +13.9 & [10.9,16.8]\\
Input $\times$ gradient & .498 & .609 & +11.2 & [8.0,14.1]\\
IG, zero              & .670 & .679 & +0.9  & [$-3.2$,5.3]\\
IG, uniform           & .643 & .527 & $-11.6$ & [$-22.8$,$-2.8$]\\
DeepLIFT, zero        & .686 & .670 & $-1.6$ & [$-6.3$,2.1]\\
ISM                   & .877 & .991 & +11.4 & [9.0,14.0]\\
\midrule
Mean                  & .646 & .686 & +4.0 & [1.2,6.4]\\
\bottomrule
\end{tabular}
\end{table}

As demonstrated in Table~\ref{tab:xai}, the preference between
architectures depends substantially on the attribution method.
Saliency, input $\times$ gradient, and ISM consistently favor
Model C across all 12 matched configurations. In contrast,
uniform-baseline IG favors Model B in 11 of the 12 comparisons,
despite its substantially weaker spacing generalization.
Differences obtained using zero-baseline IG and DeepLIFT remain
inconclusive, with bootstrap intervals encompassing zero.

The 70.0-percentage-point improvement in incorrect-spacing
rejection achieved by Model C corresponds to an average
localization improvement of only 4.0 percentage points across
the six attribution configurations. Moreover, repeating the
experimental grid yields an average improvement of 3.6
percentage points, with a 95\% bootstrap interval encompassing
zero ($-1.8$ to 7.7). The direction of individual method
comparisons is preserved across repetitions and when restricting
the analysis to jointly correctly classified positive sequences.
Evaluation of the five non-ISM configurations across all 300
test positives similarly yields an inconclusive mean difference
of 2.7 percentage points ($-1.7$ to 5.7).

\begin{figure}[!htbp]
    \centering
    \includegraphics[width=.7\linewidth]{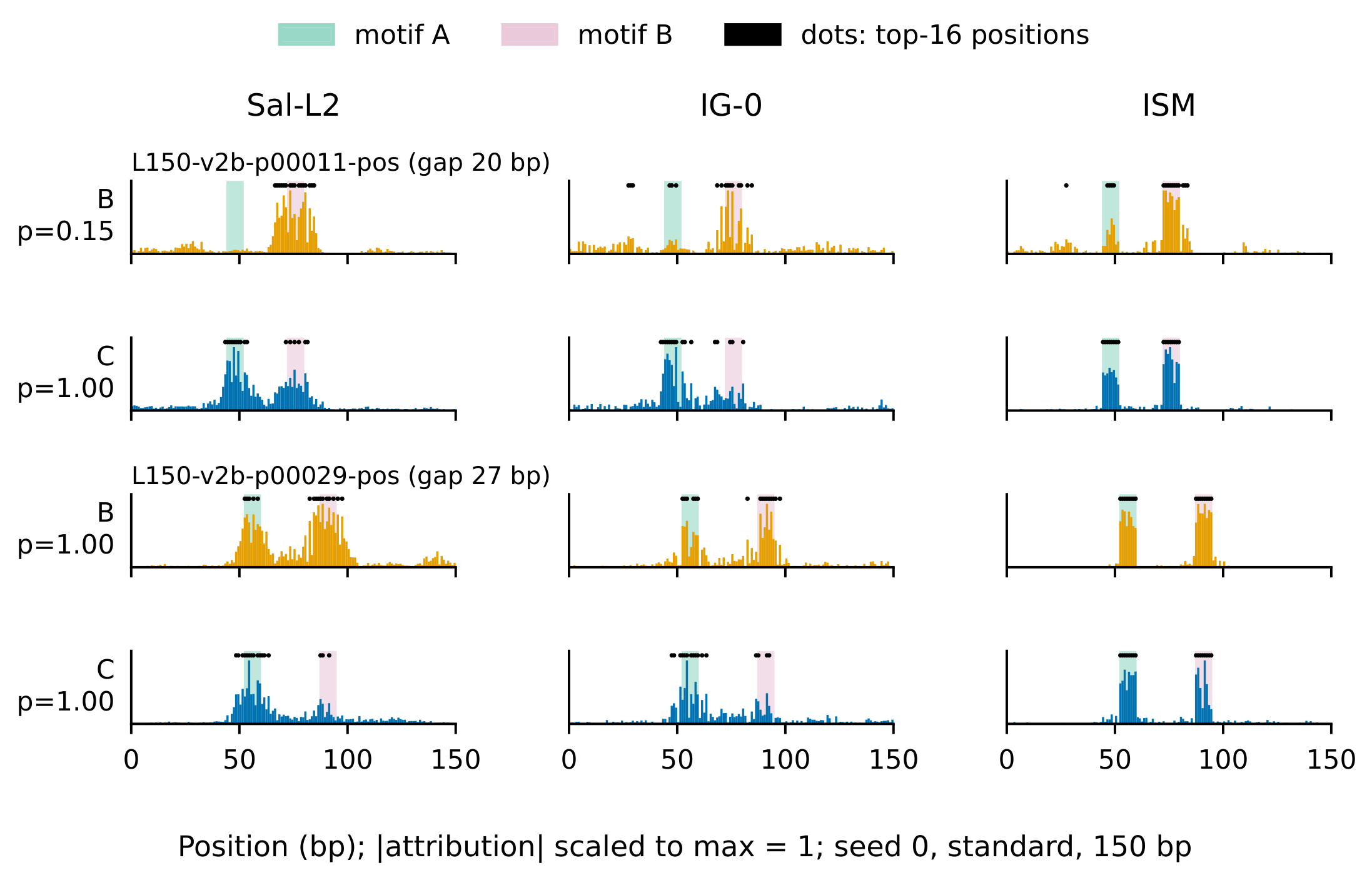}
    \caption{Nucleotide-level attribution profiles for two positive
150-bp sequences with inter-motif gaps of 20 and 27 bp.
Columns represent $L_2$ saliency, zero-baseline Integrated
Gradients, and ISM, while paired rows compare Models B and C
under forward-only training (seed 0). Green and pink regions
denote the ground-truth positions of motifs A and B, respectively,
and black markers indicate the top 16 attribution positions.
Absolute attribution scores are normalized to their respective
maxima. For the first sequence, ISM highlights both motif regions
in Model B despite its misclassification ($p=0.15$), illustrating
the discrepancy between motif localization and predictive behavior.}
    \label{fig:maps}
\end{figure}

The attribution profiles in Fig.~\ref{fig:maps} illustrate
this discrepancy at the individual-sequence level. For the
first positive sequence, ISM highlights both motif regions
in Model B despite its incorrect prediction
($p=0.15$). Thus, successful recovery of relevant nucleotide
positions can coexist with unsuccessful predictive behavior.

\paragraph{Sensitivity to localization metrics and checkpoint selection.}
The relationship between localization and spacing generalization
also depends on how localization is quantified. Evaluating only
motif A using P@8 yields between-method performance ranges of
0.591 and 0.148 for Models B and C, respectively. When both
motifs are included using P@16, the corresponding ranges become
0.380 and 0.464, with a difference of 0.084
(95\% bootstrap interval: $-0.012$ to 0.196).
Consequently, the apparent reduction in attribution-method
variability is not supported by the combined-motif evaluation.
Furthermore, the highest-ranked attribution method for Model B
changes from uniform-baseline IG to ISM.

Checkpoint selection introduces an additional source of variation.
Across all positive test sequences, the original validation-selected
checkpoints yield mean P@16 scores of 0.741 and 0.620 for Models
B and C, respectively, across the five non-ISM configurations.
Under matched training, these scores become 0.600 and 0.627,
reversing the aggregate localization preference while preserving
the substantial difference in spacing generalization.

Collectively, these findings demonstrate that attribution-based
model selection is sensitive to the explanation method,
localization metric, and checkpoint selection. Accurate motif
localization alone is therefore insufficient to establish
generalization of relationships between genomic features.
\subsection{Motif Localization and Relational Learning in Pretrained DNA Encoders}

To investigate whether the discrepancy between motif localization
and spacing generalization extends beyond CNNs, we evaluate
classifiers constructed from frozen pretrained DNA encoders.
As presented in Table~\ref{tab:frozen}, all three mean-pooled
linear classifiers achieve spacing AUROC values close to 0.5,
despite exhibiting higher overall discrimination. Nevertheless,
DNABERT-2 and NT-500M achieve motif localization scores
substantially above the random-ranking expectation of 0.107.
These observations indicate that recovering relevant sequence
features does not necessarily translate into successful
discrimination of their spatial relationships.

\begin{table}[!htbp]
\centering
\caption{Predictive discrimination and ISM-based motif localization
(P@16) of frozen DNA encoders with mean pooling and linear readouts.
Spacing AUROC compares 150 positive sequences with 54 incorrectly
spaced negatives. Localization is evaluated on 60 positive sequences.
``Both'' denotes the number of sequences with at least four
nucleotides from each motif among the top 16 attribution positions.
The 95\% percentile-bootstrap confidence intervals are conditional
on the fitted readout.}
\label{tab:frozen}
\begin{tabular}{@{}lrrrr@{}}
\toprule
Encoder & Overall AUROC & Spacing AUROC & P@16 [95\% CI] & Both\\
\midrule
DNABERT-2 & .629 & .447 & .535 [.488,.582] & 26/60\\
NT-500M   & .588 & .480 & .415 [.379,.450] & 14/60\\
HyenaDNA  & .551 & .490 & .169 [.129,.211] & 3/60\\
\bottomrule
\end{tabular}
\end{table}

The matched-pair analysis provides sequence-level evidence of
this discrepancy. Among 20 verified positive--negative pairs,
DNABERT-2 successfully localizes both motifs in nine positive
sequences while incorrectly accepting 14 corresponding invalid
configurations. Both events coexist in seven matched pairs.
Similarly, NT-500M localizes both motifs in five positives
and accepts 14 incorrectly spaced counterparts, with four
joint occurrences.

For HyenaDNA, both motifs are localized in only two positives,
while 12 invalid counterparts are accepted. Although no joint
occurrences are observed, its relatively low localization
performance and near-chance spacing AUROC do not indicate
stronger relational generalization.

These results establish that successful motif localization
and incorrect spacing discrimination can coexist within the
same matched sequence pair. However, such co-occurrences do
not establish that localization performance predicts the
likelihood of classification errors. For comparison, the
forward-only CNNs achieve mean ISM-based P@16 scores of
0.788 and 0.991 for Models B and C, respectively, on the same
60 positive sequences across three random seeds.

\paragraph{Influence of positional representations and linear readouts.}
A potential explanation for the limited spacing generalization
of the frozen-encoder classifiers is the loss of explicit
positional information during mean pooling. To investigate
this possibility, we compare ordered positional representations
with independently shuffled representations of identical
dimensionality.

At the highest evaluated positional resolution ($K=25$),
the ordered and shuffled representations yield spacing AUROC
values of 0.508 and 0.549 for DNABERT-2, 0.530 and 0.536
for NT-500M, and 0.592 and 0.530 for HyenaDNA, respectively.
The corresponding paired bootstrap intervals encompass zero,
and no improvement over mean pooling remains supported after
correction for multiple comparisons.

Furthermore, a linear classifier operating directly on
full-position one-hot sequence representations achieves a
spacing AUROC of 0.489. Thus, retaining explicit nucleotide
positions does not, by itself, ensure successful discrimination
of inter-motif relationships under the evaluated linear
readout.

A complementary experiment using NT-50M with a nonlinear
classification head yields overall classification accuracies
of 0.5014 and 0.8717 under frozen and fine-tuned conditions,
respectively. However, this comparison uses a different
encoder checkpoint and training protocol and therefore does
not directly establish an improvement in spacing generalization.

Collectively, these findings demonstrate a separation between
motif localization and spacing generalization in the
evaluated frozen-encoder classifiers. They do not establish
the absence of relational information in pretrained
representations, since such information may remain inaccessible
to the evaluated linear readouts.
\subsection{Relationship Between Strand Robustness and Motif Localization}

To examine whether strand-consistent explanations also provide
more accurate motif localization, we compare attribution maps
obtained with and without reverse-complement augmentation.
For Model C, augmentation substantially increases the mean
correlation between coordinate-aligned attribution maps from
0.015 to 0.806 across the six attribution configurations.
The corresponding improvement of 0.791 is observed across
all six length--seed combinations, with a 95\% bootstrap
interval of 0.699--0.860.

Despite this substantial improvement in explanation consistency,
forward-strand motif localization remains comparatively stable,
with mean P@16 increasing from 0.677 to 0.695. The corresponding
difference of 0.017 has a bootstrap interval encompassing zero
($-0.028$ to 0.056). A similar pattern is observed for Model B,
where aligned-map correlation increases from 0.681 to 0.778,
while forward localization changes from 0.635 to 0.656.
These findings indicate that improved explanation consistency
across sequence orientations does not necessarily translate
into improved localization accuracy.

The validity of the strand-consistency evaluation is supported
by symmetric and asymmetric controls. The symmetric predictor
achieves perfect classification agreement with a negligible
mean probability discrepancy
($D_{\mathrm{RC}}\approx1.18\times10^{-9}$), whereas the
intentionally asymmetric predictor achieves an agreement of
0.5767. Applying the reverse-complement transformation twice
also restores the original sequences and motif coordinates.
Furthermore, gradient correction~\cite{majdandzic} does not
resolve attribution disagreement in the original CNN evaluation,
with aligned-map correlation changing from $-0.073$ to $-0.080$.

\paragraph{Impact of symmetry-enforcing strategies on predictive performance.}
Enforcing reverse-complement symmetry can affect predictive
behavior independently of explanation localization. As shown
in Table~\ref{tab:symmetry}, test-time logit averaging achieves
perfect prediction agreement while maintaining an AUROC of
0.984. However, at the unchanged classification threshold,
accuracy decreases from 0.961 to 0.683.

\begin{table}[!htbp]
\centering
\caption{Comparison of reverse-complement consistency strategies
for the dilated CNN (Model C) in a separate synthetic CPU
experiment across two sequence lengths and three random seeds.
Attribution-map correlation is averaged across six
gradient- and reference-based scores, including the equivalent
signed saliency and input $\times$ gradient representations.
For test-time averaging, attribution maps are explicitly averaged
across sequence orientations.}
\label{tab:symmetry}
\begin{tabular}{@{}lrrrr@{}}
\toprule
Treatment & Accuracy & AUROC & Agreement & Map $r$\\
\midrule
Forward only              & .961 & .995 & .483 & .066\\
RC augmentation           & .907 & .973 & .921 & .705\\
Test-time logit averaging & .683 & .984 & 1.000 & 1.000\\
Conjoined training        & .929 & .979 & 1.000 & 1.000\\
\bottomrule
\end{tabular}
\end{table}

In contrast, conjoined training achieves perfect agreement
while retaining a substantially higher classification accuracy
of 0.929. The difference between AUROC and threshold-based
accuracy illustrates the importance of distinguishing predictive
discrimination from classification behavior when enforcing
strand symmetry. In particular, the reduced accuracy of
test-time averaging at the original threshold does not imply
an inherent limitation of exact reverse-complement symmetry.

The perfect map correlation obtained through explicit
attribution averaging follows directly from its symmetric
construction. However, these averaged maps are not necessarily
equivalent to attributions independently recomputed for the
combined predictor across all explanation methods.

\paragraph{Evaluation on authentic sequencing backgrounds.}
The observed strand sensitivity also extends to synthetic
motif-spacing tasks constructed using authentic sequencing
reads. Under genomic-block partitioning, the CNN achieves
a forward classification accuracy of 0.9940, while
reverse-complement augmentation increases prediction agreement
from 0.5017 to 0.9960. Similarly, the fine-tuned Nucleotide
Transformer exhibits improvements in forward accuracy from
0.9020 to 0.9594 and strand agreement from 0.4923 to 0.9276
across three random seeds.

A separate CPU-based localization analysis demonstrates that
ISM maintains strong combined-motif recovery on both authentic
and synthetic sequence backgrounds, achieving mean P@16
scores of 0.999 and 0.998, respectively. By comparison, the
corresponding single-motif P@8 scores are 0.554 and 0.524.
This further illustrates the importance of accounting for
both planted motifs when evaluating attribution localization.
Consequently, previously computed single-motif localization
scores on the genomic-block partition cannot establish
combined-motif attribution rankings.

\paragraph{Sensitivity to perturbation operators.}
Attribution-based faithfulness evaluation exhibits an additional
dependence on the perturbation operator. Across the genomic-block
partition, pairwise method-ranking reversals range from
3.5\% to 8.2\%, despite relatively high Spearman rank
correlations of 0.941--0.986.

In the original synthetic evaluation of Model C, unadjusted
paired bootstrap intervals exclude zero for 13 and 14 of
the 15 attribution-method comparisons under random and
composition-matched substitutions, respectively. These results
highlight that perturbation-based faithfulness and ground-truth
motif localization quantify different properties of attribution
methods, and that faithfulness rankings depend on both the
evaluation task and perturbation operator.

Taken together, these findings demonstrate that strand
consistency, predictive discrimination, motif localization,
and perturbation-based faithfulness represent distinct
dimensions of genomic model evaluation. Improvements in
one dimension cannot be assumed to establish improvements
in the others.
\subsection{Strand Robustness in Clinical Rifampicin-Resistance Prediction}

To investigate the clinical relevance of strand sensitivity,
we evaluate reverse-complement robustness in rifampicin-resistance
prediction from reconstructed \textit{rpoB} sequences.

\begin{figure}[!htbp]
    \centering
    \includegraphics[width=.59\linewidth]{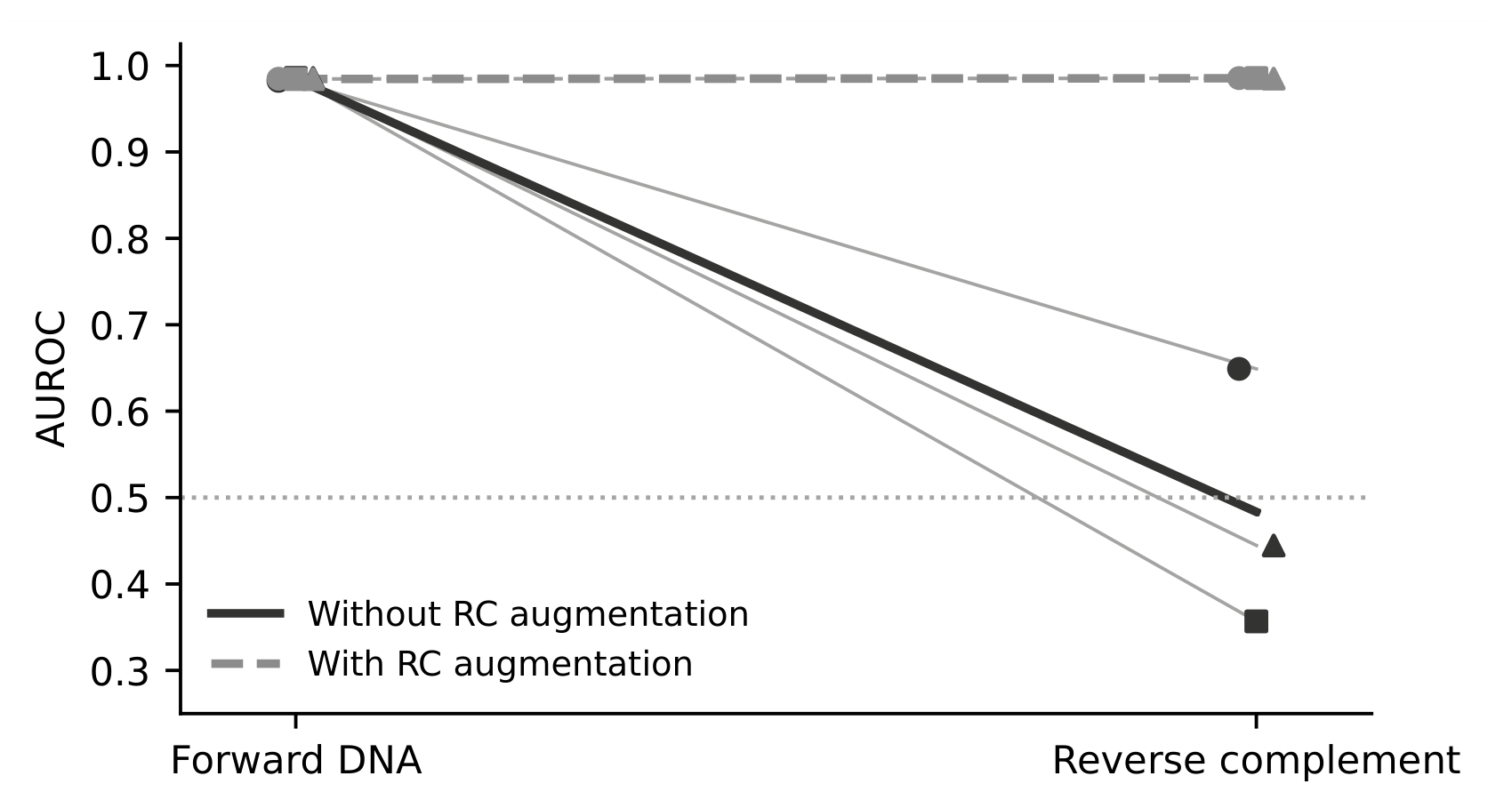}
    \caption{Effect of reverse-complement augmentation on
orientation-dependent AUROC in clinical rifampicin-resistance
prediction. Results are evaluated on 3,000 held-out development
isolates per seed. Thin lines represent individual seeds,
while thick solid and dashed lines indicate mean AUROC
without and with RC augmentation, respectively. The dotted
horizontal line indicates an AUROC of 0.5.}
    \label{fig:clinical}
\end{figure}

As illustrated in Fig.~\ref{fig:clinical}, the CNN trained
without reverse-complement augmentation achieves a mean
forward-strand AUROC of 0.9845 on held-out development isolates.
However, its mean AUROC decreases to 0.4834 when the same
sequences are presented in their reverse-complement orientation,
with individual seed values ranging from 0.3568 to 0.6489.
Reverse-complement augmentation largely eliminates this
orientation-dependent discrepancy, yielding comparable forward
and reverse-complement AUROC values of 0.9844 and 0.9853,
respectively.

Directional discrimination alone, however, provides an
incomplete characterization of strand robustness. At the
classification threshold of 0.5, all three unaugmented CNNs
classify every reverse-complement input as rifampicin-resistant.
Consequently, their observed agreement is determined entirely
by the forward-strand predicted positive rates (0.2723,
0.2603, and 0.2897), yielding chance-adjusted agreement of
$\kappa=0$ and a mean probability discrepancy of
$D_{\mathrm{RC}}=0.7163$.

Although augmentation improves reverse-complement discrimination,
substantial variability remains in probability consistency,
with $D_{\mathrm{RC}}$ values of 0.0332, 0.3669, and 0.1711
across the three seeds. Notably, one augmented model achieves
perfect agreement by classifying every isolate as resistant
in both orientations. Another achieves a reverse-complement
AUROC of 0.9855 despite a classification agreement of only
0.5790. These observations demonstrate that high directional
AUROC and perfect classification agreement do not independently
establish reliable, nondegenerate strand-invariant predictions.

\paragraph{Geographically held-out clinical evaluation.}
To assess whether the observed improvements extend to isolates
from countries excluded during model development, we evaluate
the CNN on the sealed country-held-out cohort of 7,949 isolates.
Reverse-complement augmentation substantially increases
classification agreement from 38.09\% to 97.60\%, while
reducing mean probability discrepancy from 0.6246 to 0.0343.

These improvements occur with minimal change in forward-strand
predictive discrimination. Forward AUROC remains comparable
between the unaugmented and augmented models (0.9739 and
0.9733), as does AUPRC (0.9502 and 0.9512). Balanced accuracy
changes from 0.9489 to 0.9434, indicating that the substantial
gain in strand consistency does not necessarily imply an
improvement in threshold-based classification performance.

For comparison, logistic regression, boosting, and the
catalogue-independent RRDR SNP rule achieve forward AUROC
values of 0.9689, 0.9596, and 0.9324, respectively.
Although the CNN achieves the highest forward AUROC,
logistic regression achieves the highest balanced accuracy
(0.9540), further emphasizing the distinction between
discrimination and threshold-dependent predictive behavior.

The country-held-out results provide clinical evidence that
strand consistency can be substantially improved without
materially altering forward-strand discrimination. Nevertheless,
the absence of reverse-orientation AUROC and the availability
of only one fitted model per condition limit conclusions
regarding reverse-strand discrimination and training variability.
These findings support the independent evaluation of prediction
consistency alongside conventional classification metrics in
strand-invariant genomic prediction tasks.

\section{External Biological Evidence and Explanation Reliability}

\subsection{Assessment of Independent Biological Evidence}

Although controlled motif-spacing tasks provide precisely defined
attribution targets, their biological interpretation requires
independent experimental evidence. Authentic sequencing backgrounds
alone do not establish native motif functionality, and clinically
measured resistance phenotypes provide sequence-level classification
targets rather than nucleotide-level explanation labels. Furthermore,
experimentally characterized \textit{rpoB} codons are sparse,
the clinical archive lacks nucleotide-level attribution maps,
and Reg-Seq binding windows represent inferred annotations.
We therefore examine independent experimental datasets to assess
their suitability for evaluating genomic explanations.

Using the deposited SQUID attribution maps~\cite{squid}, we
independently reproduce all 12 published aggregate CAGI5
correlations to four decimal places. To investigate whether
different explanation methods favor different predictive models,
we compare the relative preferences for ResidualBind-32 and
Basenji-32 across 14 regulatory elements. The exploratory
contrast between saliency and the mean preference of ISM
and two SQUID variants yields a difference of 0.0328
(95\% interval: $-0.0092$ to $0.0782$; exact sign-flip
$p=0.1877$). Furthermore, excluding the HBG1 element reverses
the model preference of three attribution methods. These
observations indicate sensitivity to individual regulatory
elements and do not establish systematic disagreement in
attribution-based model preferences.

We additionally investigate the reproducibility of experimentally
measured motif interactions using a factorial massively parallel
reporter assay (MPRA) dataset~\cite{donohue}. Of the 2,388
complete motif-pair instances, 2,106 are retained for equal-depth
comparisons between disjoint barcode groups.

Let $Y_{ab}$ denote normalized log reporter activity for motif
states $a,b\in\{0,1\}$. The interaction effect between two motifs
is quantified using the factorial contrast

\begin{equation}
    I_{AB}=Y_{11}-Y_{10}-Y_{01}+Y_{00}.
    \label{eq:motif_interaction}
\end{equation}

Although overall reporter activity exhibits strong replicate
correlation ($r=0.890$, 95\% interval: $0.879$--$0.899$),
the estimated interaction effects exhibit substantially weaker
reproducibility ($r=0.074$, 95\% interval: $0.048$--$0.098$).
Similarly, the reproducibility of relative absolute main-effect
magnitudes is limited ($r=0.217$, 95\% interval:
$0.186$--$0.247$), with a chance-adjusted agreement of
$\kappa=0.076$ for identifying the motif with the larger effect.

While individual main effects exhibit moderate reproducibility
($r=0.338$ and $0.361$), interaction and relative-importance
correlations remain below the prespecified reliability threshold
of 0.25. These estimates characterize reproducibility under
equal-depth barcode partitioning rather than full-depth
experimental reliability. Moreover, inter-motif spacing is
not experimentally manipulated in this dataset.

Collectively, these analyses highlight the importance of
establishing the reliability and relevance of independent
experimental annotations before employing them as biological
reference targets for attribution evaluation. They do not
constitute independent biological validation of the
spacing-generalization findings.

\subsection{Intervention-Based Explanation Reliability}

Beyond localization and strand consistency, a complementary
question is whether model behavior under sequence interventions
can provide a reliable indicator of explanation quality.
For a sequence $x$, nucleotide position $p$, and intervention
distribution $F(\cdot\mid x,p)$ over perturbed sequences $x'$,
we define intervention-based model reliance as

\begin{equation}
    r_F(x,p)=
    \mathbb{E}_{x'\sim F(\cdot\mid x,p)}
    \left|f(x)-f(x')\right|.
    \label{eq:model_reliance}
\end{equation}

This quantity characterizes the sensitivity of the model
prediction to interventions at a given nucleotide position
under the specified perturbation distribution.

To construct intervention-based reference labels, we employ
masking and nucleotide substitution, using a threshold derived
from the 70th percentile of intervention responses in the
calibration country. Binary reference labels are assigned
only when both intervention operators agree, while discordant
positions are excluded from evaluation. The positions used
for reliability scoring and reference-label construction
are disjoint. Explanation error is quantified as the difference
between the expected average precision of random ranking
and the observed average precision of input $\times$ gradient.
These reference labels characterize model reliance rather
than experimentally established biological relevance.

We evaluate whether prediction confidence,
$|f(x)-0.5|$, or the mean intervention response can identify
sequences with more reliable explanations. After calibrating
the direction of each reliability score, their performance is
assessed using the area under the risk--coverage curve
(AURC), where lower values indicate more effective selective
prediction.

Across eight usable development-country folds, prediction
confidence improves AURC relative to random selection by
0.0568 (95\% interval: $0.0091$--$0.1044$). In contrast,
the intervention-based reliability score provides only
a marginal improvement of 0.0011 over prediction confidence,
with a paired AURC difference of $-0.0011$
(95\% interval: $-0.0039$ to $0.0018$). This improvement
falls substantially below the prespecified target of 0.05.

These findings provide no compelling evidence that the
evaluated intervention-based score improves explanation
reliability estimation beyond conventional prediction
confidence. However, they do not establish equivalence
between the two approaches. The analysis remains exploratory,
given the use of a single random seed, overlapping training
folds, and the lack of established within-fold genomic-neighbor
exclusions employed in the primary clinical evaluation.

\section{Discussion and Conclusion}

The findings of StrandXAI demonstrate that accurate motif
localization is insufficient to establish whether genomic models
have learned meaningful relationships between sequence features.
Although the evaluated convolutional architectures exhibit
substantially different spacing-generalization capabilities,
their attribution-based localization preferences vary across
explanation methods. In particular, the ability of a
spacing-independent motif scanner to achieve perfect localization
illustrates a fundamental limitation of position-based explanation
evaluation: identifying relevant features does not necessarily
establish how those features are jointly utilized by a model.

This distinction has important implications for attribution-based
model selection. A model may receive favorable explanation scores
while exhibiting substantially weaker generalization of
inter-motif relationships. Although matching optimization budgets
rules out unequal training duration as the sole explanation
for the observed behavioral gap, the sensitivity of localization
rankings to checkpoint selection further highlights the importance
of controlled experimental comparisons.

The results obtained from frozen pretrained DNA encoders extend
this observation beyond CNN architectures. The coexistence of
successful motif localization and spacing-related prediction
errors suggests that attribution maps can reveal relevant
sequence regions without establishing whether the predictive
model effectively exploits their spatial relationships. However,
these findings characterize the evaluated encoder--readout
combinations rather than the representational capabilities
of the pretrained encoders themselves.

A complementary finding concerns the distinction between
predictive performance and reverse-complement robustness.
The clinical evaluation demonstrates that substantial
orientation-dependent discrepancies can remain undetected
when models are evaluated exclusively using forward-strand
discrimination. Furthermore, improvements in strand agreement
and explanation consistency do not necessarily correspond to
improvements in localization accuracy or threshold-dependent
classification performance. These observations emphasize
the importance of jointly assessing directional discrimination,
probability consistency, classification agreement, and
coordinate-aligned explanations.

The examination of independent biological datasets additionally
highlights the importance of reference-label reliability in
genomic explanation evaluation. Accurate prediction of measured
phenotypes does not establish biological validity at the
nucleotide level, and experimentally derived interaction
measurements must demonstrate sufficient reproducibility
before serving as reliable explanation targets.

Collectively, our findings motivate an evaluation paradigm
that considers motif localization, relational generalization,
and strand robustness as complementary rather than interchangeable
properties. Genomic XAI evaluation should therefore incorporate
controlled perturbations of feature relationships, paired
orientation-based comparisons, and appropriately calibrated
classification thresholds. Such evaluations can provide a
more comprehensive characterization of genomic model behavior
than predictive discrimination or attribution localization alone.

\paragraph{Limitations.}
The architectural comparison does not isolate receptive field
size from the spatial sampling effects of dilation.
Furthermore, the 150-bp dataset includes only excessively
large invalid gaps, while the limited number of random seeds,
sequence lengths, and synthetic grammars constrains
generalizability. The frozen-encoder evaluation is limited
to one fitted readout and one attribution method per encoder,
with 20 verified matched pairs. Authentic sequencing-background
results apply only to retained mapped reads, particularly
limiting coverage of \textit{B. subtilis}. The external
biological analyses do not establish native motif-function
validation. Clinical findings are restricted to one locus,
phenotype, CNN architecture, and data collection, with
geographic holdout conducted within the same study.
The practical relevance of strand robustness depends on
sequence preprocessing, and no deployed clinical failure
was evaluated. Finally, floating-point saturation may
introduce prediction ties, limiting the interpretation of
reverse-complement AUROC. Further investigation across
diverse genomic tasks and independent biological datasets
is therefore necessary.

\paragraph{Acknowledgments.}
M.A. acknowledges funding support from Georgia State University
(GSU), comprising a startup fund jointly provided by the
Department of Computer Science and the College of Arts and
Sciences, and a Faculty Internal Grant (FIG). M.A. also
acknowledges two industrial gifts from Advanced Micro Devices
(AMD), Inc. We acknowledge the AMD University Program's AI \&
HPC Cluster for providing the computational resources used
to develop this work.
\paragraph{Code Availability.}
The source code for StrandXAI is publicly available at
\url{https://github.com/ALSER-Lab/StrandXAI}.

\end{document}